\documentclass[conference,9pt]{IEEEtran}
\IEEEoverridecommandlockouts
\usepackage{amsmath,amssymb}
\usepackage{booktabs,tabularx,multirow}
\usepackage{algorithm}
\usepackage[noend]{algpseudocode}
\usepackage{graphicx}
\usepackage{xcolor}
\usepackage{cite}
\usepackage[normalem]{ulem}
\usepackage[colorlinks=true,linkcolor=blue,citecolor=blue,urlcolor=blue,bookmarks=false,pdfpagemode=UseNone]{hyperref}

\begin{document}

\title{HiVa-GRPO: Calibrated Hints and Harder Variants\\for Reinforcement Learning of Verilog Generation}
\author{\IEEEauthorblockN{Armin Abdollahi, Negin Ashrafi, Mehdi Kamal, Massoud Pedram}
\IEEEauthorblockA{University of Southern California\\
Los Angeles, CA, USA\\
\{arminabd, ashrafin, mehdi.kamal, pedram\}@usc.edu}}
\maketitle

\begin{abstract}
Reinforcement learning with verifiable rewards has become the main recipe for training large language models (LLMs) to write Verilog, and group relative policy optimization (GRPO) is its most common form. GRPO learns only from groups of rollouts whose rewards differ. On a verified Verilog corpus, however, a large share of problems never produce a useful group: when the policy passes every rollout, the group has no gradient, and when it fails every rollout, the partial-credit reward at best favors slightly better incorrect designs. Existing Verilog RL pipelines simply discard these problems. We present HiVa-GRPO, which recovers a learning signal in both regimes. Problems the policy cannot solve receive hinted specifications that make them easier. Problems it has mastered receive harder variants with their own reference design and testbench, accepted only after simulation checks. Every hint and variant is calibrated on the policy, and the method only adds training groups, so every update of vanilla GRPO is kept. Applied to CodeV-R1 with only 600 training problems, HiVa-GRPO reaches 71.3\% pass@1 on VerilogEval v2 and 71.2\% on RTLLM v2, a new state of the art among 7B Verilog models. It improves every model we apply it to: three other recent Verilog models trained with RL or preference optimization gain 1.9 to 4.7 points of pass@1, and a general code model gains about 10 points. On the same problems, it outperforms vanilla GRPO trained with the same number of rollouts.
\end{abstract}

\section{Introduction}
Large language models (LLMs) are increasingly used to write register-transfer level (RTL) code from natural-language specifications, and benchmarks such as VerilogEval~\cite{liu2023verilogeval,pinckney2025revisiting} and RTLLM~\cite{lu2024rtllm,liu2024openllmrtl} now measure functional correctness by simulation. Early Verilog models relied on supervised fine-tuning on larger and cleaner corpora~\cite{liu2024rtlcoder,zhao2024codev,cui2024origen,liu2025craftrtl}. Following the success of reinforcement learning with verifiable rewards in reasoning~\cite{guo2025deepseekr1,shao2024deepseekmath}, recent models add an RL stage in which a simulator scores each generated design against a testbench~\cite{zhu2025codevr1,wang2025verireason,verirl,chen2025chipseek,csca}. Hardware is a natural fit for this recipe: the reward is cheap, automatic and exact. 

The most common RL algorithm in this line of work is group relative policy optimization (GRPO)~\cite{shao2024deepseekmath}. GRPO samples a group of rollouts per problem and normalizes each reward by the group mean and standard deviation. A group in which every rollout receives the same reward therefore has zero advantage and contributes no gradient. On Verilog, groups without a useful signal are common. On a problem the policy has mastered, every rollout passes and the group has zero advantage. On a problem beyond the policy, every rollout fails; the testbench reward still gives partial credit for matching cycles, but normalization amplifies small differences between incorrect designs, and no rollout shows the correct behaviour. On our verified corpus, 37.5\% of the problems fall into one of these two classes for a general code model before training starts, and for a model already trained with RL the all-pass share is larger still. Existing work removes these problems: VeriReason~\cite{wang2025verireason} filters them out before training, and CodeV-R1~\cite{zhu2025codevr1} uses dynamic sampling~\cite{yu2025dapo} to discard zero-variance groups. Discarding loses the hardest problems, where the policy has the most to learn, and the easiest ones, where training could push it further.

We take the opposite approach and change the problem instead of dropping it. HiVa-GRPO (\textbf{Hi}nts and \textbf{Va}riants) gives each no-pass problem a ladder of \emph{hinted specifications}: natural rewrites of the specification that make key design decisions explicit, without revealing code. Each all-pass problem receives \emph{harder variants}, each with a new specification, reference design and testbench. A variant is accepted only if its reference passes its own testbench, the original reference fails the new testbench, and the testbench detects an injected mutant. Hints are known from mathematical reasoning~\cite{yan2025luffy,zhang2025scafgrpo}. Hardware adds what mathematics lacks: a simulator that can verify a harder variant, so both failure regimes can be addressed. Every hint and variant is calibrated on the policy, so that its group is likely to contain both passing and failing rollouts. Calibration matters because the generator's intended difficulty is a poor guide: a hint that states more of the design can still be harder for the policy than one that states less (Table~\ref{tab:example}). During training, the plain group of every problem is always trained, and calibrated groups are only added. An extra group is triggered in the same step in which a plain group is stuck or saturated, and a second, stronger or harder attempt follows at once if the first shows no spread, so a problem that is drawn only a few times during training still yields a usable signal.

Our contributions are:
\begin{itemize}
\item We identify and quantify the zero-signal failure mode of GRPO on Verilog with policy-relative problem classes, using a corpus of 1,360 problems whose testbenches are validated by mutation testing.
\item We propose HiVa-GRPO, which recovers signal on both sides: calibrated hint ladders for no-pass problems and simulation-gated harder variants for all-pass problems, injected additively during training. HiVa-GRPO acts only on the inputs of the policy and applies to any base model.
\item Applied to CodeV-R1, HiVa-GRPO sets a new state of the art among 7B models: 71.3\% pass@1 on VerilogEval v2 and 71.2\% on RTLLM v2. It improves all five 7B models we train on both benchmarks, including four recent Verilog models trained with RL or preference optimization, with only 600 training problems. Ablations show that hints and variants are complementary and that the additive rule is necessary.
\end{itemize}

\section{Related Work}
Among LLMs for Verilog generation, supervised models improve the training data: RTLCoder~\cite{liu2024rtlcoder} builds an open Verilog corpus, CodeV~\cite{zhao2024codev} and OriGen~\cite{cui2024origen} augment them with summarization and code-to-code self-reflection, and CraftRTL~\cite{liu2025craftrtl} and HaVen~\cite{yang2025haven} target non-textual structures and hallucinations. RL-based models improve the reward or the credit assignment. CodeV-R1~\cite{zhu2025codevr1} distills reasoning traces and then trains with adaptive dynamic sampling. VeriReason~\cite{wang2025verireason} and VeriRL~\cite{verirl} use testbench feedback with GRPO and Reinforce++, ChipSeek~\cite{chen2025chipseek} adds a hierarchical reward from EDA tools, VeriPrefer~\cite{veriprefer} applies DPO on testbench-derived preference pairs, QiMeng-CRUX~\cite{crux} trains through a structured intermediate representation, and CSCA~\cite{csca} assigns credit to individual signals. None of these methods creates a learning signal for problems whose rollouts all receive the same reward; they keep such problems out of training.

Several methods address groups with zero advantage. DAPO~\cite{yu2025dapo} discards zero-variance groups and resamples, and difficulty filters remove problems outside a target pass-rate range before training~\cite{wang2025verireason}. In mathematical reasoning, LUFFY~\cite{yan2025luffy} mixes off-policy solution traces into the rollouts and Scaf-GRPO~\cite{zhang2025scafgrpo} adds progressively stronger hints to the prompt of failing problems. DIVA-GRPO~\cite{gao2026divagrpo} samples problem variants of adapted difficulty for multimodal reasoning. These methods address the failing side only or use variants without verification. HiVa-GRPO handles both sides, verifies every variant by simulation, and measures the difficulty of every hint and variant on the policy before training.

Orthogonal to training, agentic frameworks wrap large LLMs with tools at inference time. VerilogCoder~\cite{ho2025verilogcoder} plans with a task graph and debugs with AST-based waveform tracing. MAGE~\cite{zhao2024mage} coordinates testbench, generation, judge and debug agents with high-temperature sampling. HDLForge~\cite{abdollahi2026hdlforge} runs a compact coder first and escalates to a larger model only when compile, lint and test diagnostics require it, with a counterexample-guided formal agent. These frameworks improve the inference pipeline, whereas HiVa-GRPO improves the underlying model; a stronger small coder can directly serve as the first stage of such frameworks.

A parallel line of work predicts or optimizes power, performance and area (PPA). MasterRTL~\cite{fang2023masterrtl} estimates PPA before synthesis. RocketPPA~\cite{abdollahi2026rocketppa} predicts PPA from Verilog with a single LLM across technology nodes and optimization styles, and TimingLLM~\cite{abdollahi2026timingllm} predicts post-synthesis worst and total negative slack directly from Verilog with a two-stage retrieval-augmented pipeline. For generation, ChipSeek~\cite{chen2025chipseek} and VeriOpt~\cite{tasnia2025veriopt} optimize PPA with EDA-in-the-loop rewards and multi-role LLMs, and PRISM~\cite{abdollahi2026prism} rewrites RTL under a fixed budget of commercial synthesis calls, using a preference-based reward model to decide which candidates to synthesize and keeping a set of non-dominated designs. HiVa-GRPO targets functional correctness, but its additive scheme accepts any verifiable reward, including rewards from such PPA and timing predictors.

\section{Methodology}
\label{sec:method}

\begin{figure*}[t]
  \centering
  \includegraphics[width=\textwidth]{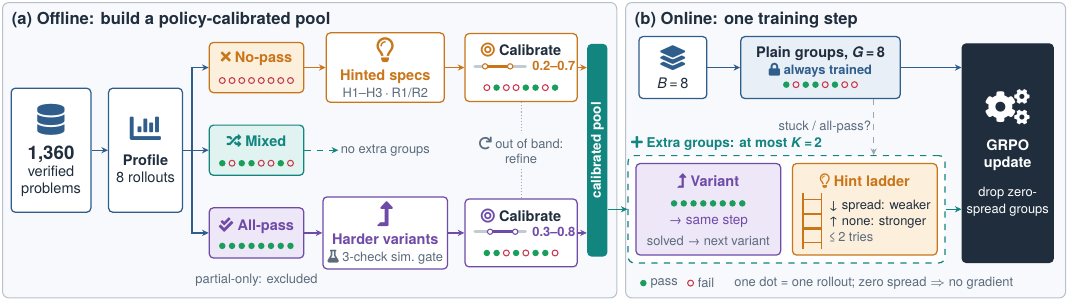}
  \caption{HiVa-GRPO. Offline: problems are profiled on the base policy; no-pass problems receive hints and all-pass problems receive harder variants, each verified by simulation and calibrated on the policy. Online: the plain group of every problem is always trained; at most two extra groups (a harder variant or a hinted group) are added per step.}
  \label{fig:overview}
\end{figure*}

We first build a verified Verilog training corpus with a reliable reward (Section~\ref{sec:data}).
Training GRPO on this corpus exposes a failure mode: GRPO learns only from groups whose rewards differ, yet a large share of problems produce groups in which every rollout receives the same reward (Section~\ref{sec:prelim}).
These are problems the policy cannot yet solve (\emph{no-pass}) and problems it has already mastered (\emph{all-pass}).
HiVa-GRPO (\textbf{Hi}nts and \textbf{Va}riants) recovers a learning signal in exactly these two regimes.
No-pass problems receive \emph{hints} that make them easier.
All-pass problems receive verified \emph{harder variants}.
Every hint and variant is calibrated on the policy being trained.
The method is strictly additive: every group that vanilla GRPO would train is trained unchanged, and HiVa-GRPO only adds groups.
Because HiVa-GRPO acts only on the inputs of the policy, adjusting how hard each problem is and how much the rewards within a group vary, it is model-agnostic.
It requires no change to the architecture, the reward or the optimizer, and the only model-specific step is measuring difficulty on the policy being trained.
It therefore applies to any base model trained with group-relative policy optimization on a verifiable reward.
Fig.~\ref{fig:overview} shows the two stages:
an offline stage that builds and calibrates the hint and variant pool (Sections~\ref{sec:select}--\ref{sec:pool}),
and an online stage that injects pool entries during training (Section~\ref{sec:online}).

\subsection{Verified Training Corpus and Reward}
\label{sec:data}

We study specification-to-RTL generation. Given a specification, the model must produce a complete, synthesizable Verilog implementation of the named top module.
No module header is given, so the interface must be inferred from the specification.

To build the training corpus, we start from the CodeV-R1 RL split (3,133 problems) and the VeriReason problems that come with testbenches (1,149 problems), each paired with a reference RTL.
Table~\ref{tab:funnel} summarizes the filters.
(i)~\emph{Decontamination} against both evaluation benchmarks, VerilogEval v2 and RTLLM v2, removes a problem if its specification shares a 13-word $n$-gram with a benchmark prompt, if $\geq\!30\%$ of its 8-grams occur in a single benchmark prompt, or if its identifier-normalized reference shares $\geq\!60\%$ of its 12-token $n$-grams with a benchmark reference in both directions.
(ii)~\emph{Reference self-check}: the reference must score $1.0$ on its own grader.
(iii)~\emph{Reward non-triviality}: we create up to four single-point mutants of the reference with seven operators
(\texttt{\&}$\to$\texttt{|}, \texttt{|}$\to$\texttt{\&}, \texttt{+}$\to$\texttt{-}, \texttt{==}$\to$\texttt{!=}, \texttt{posedge}$\to$\texttt{negedge}, \texttt{1'b0}$\to$\texttt{1'b1}, and inverting the right-hand side of a non-blocking assignment).
A problem is kept only if its grader rejects at least one mutant, so near-miss code cannot collect the full reward.
(iv)~\emph{Interface check}: every port must be named in the specification, since the model receives no header.
The resulting pool has 1,400 problems (1,048 CodeV, 352 VeriReason), of which 1,360 pass the interface check and are eligible for training.

\begin{table}[t]
  \centering
  \caption{Training-corpus funnel.}
  \label{tab:funnel}
  \small
  \begin{tabular}{@{}lr@{}}
    \toprule
    Stage & Problems \\
    \midrule
    Raw (CodeV-R1 RL 3,133 + VeriReason 1,149) & 4,282 \\
    After decontamination (VerilogEval v2, RTLLM v2) & 4,275 \\
    After reference self-check & 4,080 \\
    Sampled after mutation filter (69.6--76.5\% pass rate) & 1,400 \\
    After interface check (training-eligible) & 1,360 \\
    \bottomrule
  \end{tabular}
\end{table}

The reward is a differential testbench score.
The candidate and the reference are instantiated side by side, reset is held, and random inputs are driven for 400 cycles.
After every clock edge all outputs are compared with \texttt{===}, so an \texttt{X} mismatch counts as a failure.
The reward is the fraction of cycles in which all outputs match.
A compile failure or a missing result scores $0$.
A rollout counts as \emph{correct} only at reward $1.0$; partial rewards still produce a GRPO signal.

\subsection{The Zero-Signal Problem}
\label{sec:prelim}

Let $\pi_\theta$ be the policy and $x$ a natural-language specification.
GRPO samples a group of $G$ completions $y_1,\dots,y_G \sim \pi_\theta(\cdot\mid x)$, scores each with a reward $r_i\in[0,1]$, and assigns the group-normalized advantage
\begin{equation}
  A_i = \frac{r_i-\mu}{\sigma+\epsilon},
  \qquad \mu=\tfrac{1}{G}\textstyle\sum_j r_j,\;\; \sigma=\mathrm{std}(r_{1:G}).
  \label{eq:adv}
\end{equation}
We train fully on-policy, with one update per batch and no KL penalty, and minimize
\begin{equation}
  \mathcal{L}(\theta) = -\frac{1}{|\mathcal{S}|}\sum_{(x,y)\in\mathcal{S}} A(y)\,\frac{1}{|y|}\sum_{t=1}^{|y|}\log\pi_\theta(y_t\mid x,y_{<t}),
  \label{eq:loss}
\end{equation}
where $\mathcal{S}$ is the set of trained sequences.
If $\sigma=0$, every $A_i$ is zero and the group contributes no gradient.

On a verified corpus, groups without a useful signal are common. For a problem the policy has already mastered, every rollout scores 1.0, so $\sigma=0$ and the group contributes no gradient. For a problem beyond the policy's ability, every rollout fails, but the reward of Section~\ref{sec:data} is not binary: failing rollouts can still differ slightly in the fraction of matching cycles. Such a group can have $\sigma>0$, and Eq.~\eqref{eq:adv} rescales this residual spread to unit scale. The update then reinforces whichever incorrect design matches a few more cycles, while no rollout in the group shows the correct behaviour. We call both cases \emph{zero-signal}: the group yields either no gradient or a gradient that cannot point toward a correct design.
Which problems fall into each case is not a fixed property of the corpus: it depends on the policy being trained, so the same problem can be no-pass for one model and mixed or all-pass for another.

To make this precise, let $p(x)$ be the probability that a single rollout is fully correct.
A group can reinforce a correct design over an incorrect one only if it contains both, which happens with probability
\begin{equation}
  P_{\text{spread}}(p) = 1 - p^G - (1-p)^G .
  \label{eq:pspread}
\end{equation}
With $G=8$, a problem with $p=0.05$ (or $0.95$) yields no such gradient in $66\%$ of its draws, whereas a problem with $p=0.5$ almost always yields one ($99.2\%$).
Hints raise $p(x)$; harder variants lower it.
We therefore construct both so that each lands inside a target band.
We use $[0.2,0.7]$ for hints and $[0.3,0.8]$ for variants; for $p$ inside both bands, Eq.~\eqref{eq:pspread} gives a trainable group in at least 83\% of draws. In practice we calibrate on the mean reward of 8 rollouts, which is cheaper to estimate than $p$ but only a heuristic: it upper-bounds the full-pass fraction, so a candidate whose rollouts all match 40\% of cycles is in band with $p=0$.  The 83\% guarantee therefore does not transfer to the calibrated pool; Table~\ref{tab:signal} reports how often groups are mixed during training.

\subsection{Policy-Relative Problem Classes}
\label{sec:select}

Because the affected problems depend on the policy, HiVa-GRPO identifies them separately for each base model, from that model's own profile.
From the 8-rollout profile, each eligible problem is assigned to one class:
\emph{all-pass} (all 8 rollouts score $1.0$),
\emph{no-pass} (all 8 score $\leq 0.1$),
\emph{mixed} (at least one scores $1.0$ and at least one does not), or
\emph{partial-only} (none is correct but at least one scores above $0.1$).
Partial-only problems are excluded, so every training problem belongs to exactly one regime.
No-pass problems receive hints, all-pass problems receive harder variants, and mixed problems are trained as in vanilla GRPO.

\subsection{Calibrated Hint and Variant Pool}
\label{sec:pool}

An LLM generates the pool offline, and every candidate is then measured on the policy.
The generator's notion of difficulty is never trusted: LLM judgments can contradict the evidence they are given and shift with how a question is framed~\cite{ashrafi2026mutation}, so we measure every candidate instead of asking the generator.

To make hints and variants controllable, we define hardware-aware difficulty \emph{levers} for nine design types (Table~\ref{tab:levers}).
\emph{Hint levers} pin down what a specification leaves implicit, such as reset semantics, clock edge and per-output latency, widths and signedness, and behaviour in unlisted cases, together with type-specific items such as FSM state tables or FIFO pointer rules.
\emph{Harder levers} are realistic one-step design extensions, such as removing implementation guidance from the specification while keeping its behaviour fully determined (\emph{de-hinting}), adding a synchronous clear with an exact priority, or parameterizing a width.

\begin{table}[t]
  \centering
  \caption{Lever catalog (abridged). Every type also uses the generic levers in the first row.}
  \label{tab:levers}
  \footnotesize
  \setlength{\tabcolsep}{3pt}
  \begin{tabularx}{\columnwidth}{@{}l>{\raggedright\arraybackslash}X>{\raggedright\arraybackslash}X@{}}
    \toprule
    Type & Hint levers & Harder levers \\
    \midrule
    any      & reset semantics, edge \& latency, widths/signedness, unlisted cases & de-hint, sync clear, parameterize \\
    FSM      & state table, transition conditions, Moore vs.\ Mealy & add states, condition priority, registered outputs \\
    counter  & terminal count, enable priority & up/down/load, saturate, prescaler \\
    FIFO/mem & pointer rule, read latency, simultaneous R/W & almost flags, count output, R/W collision \\
    ALU      & operand format, overflow, bit ordering & saturation, status flags, signed mode \\
    shift    & bit order, frame boundary & framing, parity, variable length \\
    protocol & transfer rule, stability rule & back-pressure, hold-stable, burst \\
    pipeline & stage map, valid propagation & stall, flush, bypass \\
    comb.    & truth function, priority encoding & extra mode, corner cases \\
    \bottomrule
  \end{tabularx}
\end{table}

To generate the candidates, we use Claude Opus 5.5 (adaptive thinking, high effort).
For each selected problem, one call classifies the design type and picks three hint levers and three harder levers that fit the design.
For an all-pass problem, three calls each write one harder variant (lever A, lever B, and A+B), each with a new specification and a new reference RTL; we denote them +1 and +2 by the number of levers applied.

A no-pass problem receives easier versions of its own specification, which we call \emph{hinted specifications}.
A hinted specification is a complete, self-contained rewrite of the original problem: it describes the same design in the same format, but states explicitly what the original leaves implicit.
It carries no separate hint section or marker, so a hinted problem reads like any other problem, as the problems seen at evaluation do. A hint thus plays the role of the teacher in teacher--student training~\cite{jin2025novel}: it supplies a stronger signal during training that the policy must later do without.
One call writes three LLM-written versions, of increasing explicitness:
\textbf{H1} makes a single hint lever explicit (e.g., the full state table of an FSM);
\textbf{H2} makes all three selected levers explicit; and
\textbf{H3} adds to H2 a complete interface and behaviour contract: the ports, their timing, and the expected output in every case, including cases the specification does not list.
Every LLM-written version is checked automatically for Verilog code, so none contains any.
Two rule-based versions, derived from the reference, form a \emph{partial-solution fallback}:
\textbf{R1} presents the specification together with the module header and its port and signal declarations, and \textbf{R2} additionally provides the first half of the reference logic.
R1 and R2 are the only versions that expose reference code.
The numbering reflects intended scope only; the difficulty of every hint is measured on the policy before use.

Every variant must pass a simulation gate before it is used. A variant is accepted only if
(i)~its new reference passes its own testbench,
(ii)~the \emph{original} reference fails the new testbench, so the variant truly demands new behaviour, and
(iii)~the new testbench rejects at least one mutant of the new reference, so the test is not weak.
Without the gate, a variant could be satisfied by the original design or carry an uninformative test; both failure modes occur in practice. Likewise, an augmented test view may no longer show the labeled object~\cite{razmara2026safe}.

Generated candidates are then calibrated on the policy itself. Each hint and each gated variant is sampled 8 times on the base policy at the training temperature, and its mean reward is recorded.
A candidate is kept only inside its band: $[0.2,0.7]$ for hints, so the problem becomes neither trivial nor remains stuck, and $[0.3,0.8]$ for variants, a heuristic motivated by Eq.~\eqref{eq:pspread}.
Measured candidates are cached, so calibration is incremental.

For a problem with no in-band candidate, the generator is shown its candidates together with their measured rewards.
It writes one new hint (H4, H5, \ldots) (weaker, stronger or in between) or one new variant (milder, harder or using a different lever) aimed at the band, which is then calibrated.
We run one refinement round per training set; a problem reused from an earlier set keeps its earlier refinements.

Hint and variant texts are reused when another base model selects the same problem, but calibration is always repeated on the new policy.
Measured difficulty is never transferred between models.
Adopting a new base model therefore needs no new design work: profiling, calibration and a short refinement round on that model adapt the same pool to it.

Table~\ref{tab:example} shows why measurement is needed:
measured difficulty does not follow the generator's intended order, either across hint scopes or across lever counts.

\begin{table}[t]
  \centering
  \caption{Measured mean reward (8 rollouts, base policy) of generated candidates. Shaded: inside the band.}
  \label{tab:example}
  \footnotesize
  \setlength{\tabcolsep}{4pt}
  \begin{tabular}{@{}llcc@{}}
    \toprule
    Problem & Candidate & Mean & In band \\
    \midrule
    \multirow{6}{*}{\shortstack[l]{FSM, 5 states\\(no-pass)}}
      & original & 0.000 & -- \\
      & + H1 (state table) & 0.259 & \checkmark \\
      & + H2 (three levers) & 0.625 & \checkmark \\
      & + H3 (full contract) & 0.440 & \checkmark \\
      & + R1 (header) & 0.109 & \\
      & + R2 (partial logic) & 0.101 & \\
    \midrule
    \multirow{4}{*}{\shortstack[l]{4-bit counter\\(all-pass)}}
      & original & 1.000 & -- \\
      & +1 up/down/load & 0.775 & \checkmark \\
      & +1 saturate & 0.488 & \checkmark \\
      & +2 both & 0.591 & \checkmark \\
    \bottomrule
  \end{tabular}
\end{table}

\subsection{Online Additive Training}
\label{sec:online}

Algorithm~\ref{alg:hiva} gives one training step.
As in vanilla GRPO, each step draws $B=8$ problems from a per-epoch random permutation and samples $G=8$ rollouts for each.
The plain group of every problem is always trained, unchanged.
HiVa-GRPO trains at most $K=2$ extra groups per step, so at most 80 rollouts enter an update. Sampling can exceed this: a hint or variant slot draws a second group when the first shows no spread, so a step samples at most $64+2\cdot2\cdot8=96$ rollouts; in practice it samples 78.4 on average (Table~\ref{tab:signal}). We count every sampled rollout, and the rollout-matched baseline is matched on this count.
Extra groups use the same reward, group size and advantage normalization (Eq.~\ref{eq:adv}) as plain groups, and, like plain groups, are dropped if their rewards show no spread.

For all-pass problems, a group is \emph{saturated} when the problem is on the all-pass list and every rollout scores $1.0$.
A saturated group takes one of the remaining extra slots, and in the same step the problem also trains a group on its current harder variant, using the variant's own specification and testbench.
Variants are ordered from mildest to hardest; when a variant group is itself all-pass, the problem advances to the next variant and, as with hints, a second variant group is sampled in the same step. A variant that is too hard is kept, since the one before it was already all-pass.
The $K=2$ slots are split evenly: one goes to a stuck group and one to a saturated group, each taken in batch order. If a step has no group of one kind, its slot passes to the other kind, so neither slot is left idle. Extra groups are triggered in the same step, not after repeated observations, because each problem is drawn only about 2.7 times in 200 steps (600 problems, eight per step); waiting for a second stuck or saturated draw would leave most problems without any extra group. For the same reason the second attempt happens within the step: a problem drawn now is not seen again for about 75 steps on average. The even split keeps one side from taking both slots, since stuck and saturated groups compete for the same budget.

For no-pass problems, a group is \emph{stuck} when the problem is on the no-pass list and every rollout scores $\leq 0.1$.
Each no-pass problem keeps a ladder: its in-band hints sorted by measured mean reward, lowest first, so the weakest effective help comes first.
Its level $\ell$ starts at $0$.
A stuck group takes one of the remaining extra slots and makes up to two hinted attempts.
Each attempt samples a new group of $G$ rollouts on the hinted specification $x^{h}$ at the current level, which replaces the original specification $x$, graded by the \emph{original} testbench.
If the hinted group shows reward spread, it is trained and $\ell$ moves one step down (weaker help next time).
Otherwise $\ell$ moves one step up and the next attempt uses the stronger hint.
If the top of the ladder is still stuck, nothing is trained from hints in that step.
A no-pass problem without any in-band hint uses a fixed fallback ladder instead: the hints from our earlier uncalibrated pool, followed by R1 and R2. Their difficulty was not measured on the policy.

The hinted group is trained on the prompt it was sampled from, i.e.\ Eq.~\eqref{eq:loss} uses $\log\pi_\theta(y\mid x^{h})$, with advantages normalized within the hinted group.
The reinforced tokens are complete implementations of the original behaviour, and the prompt has the same form as an ordinary problem.
As the ladder anneals toward weaker hints, the hinted specification moves back toward the original one.
Hints are used only during training and never at evaluation.

\begin{algorithm}[t]
  \caption{One HiVa-GRPO training step}
  \label{alg:hiva}
  \small
  \begin{algorithmic}[1]
    \Require batch $\mathcal{B}$ of $B$ problems; pool (hint ladders $\mathcal{H}_x$, variants $\mathcal{V}_x$); levels $\ell_x, v_x$; cap $K$
    \State $\mathcal{S}\gets\emptyset$
    \ForAll{$x\in\mathcal{B}$} \Comment{plain groups: always trained}
      \State $Y_x\sim\pi_\theta(\cdot\mid x)^G$; \; $\mathcal{S}\gets\mathcal{S}\cup\textsc{Grp}(x,Y_x)$
    \EndFor
    \State $\mathcal{A},\mathcal{U}\gets$ saturated, stuck problems of $\mathcal{B}$, in batch order
    \State $k_h\gets\min(|\mathcal{U}|,\,K-\min(|\mathcal{A}|,1))$; \; $k_v\gets\min(|\mathcal{A}|,\,K-k_h)$ \Comment{1+1}
    \ForAll{$x$ among the first $k_v$ of $\mathcal{A}$} \Comment{harder variant}
        \For{attempt $=1,2$}
          \State $x' \gets \mathcal{V}_x[v_x]$; \; $Y'\sim\pi_\theta(\cdot\mid x')^G$
          \If{$Y'$ all-pass} $v_x\gets\min(v_x+1,|\mathcal{V}_x|)$
          \Else \; $\mathcal{S}\gets\mathcal{S}\cup\textsc{Grp}(x',Y')$; \textbf{break}
          \EndIf
        \EndFor
    \EndFor
    \ForAll{$x$ among the first $k_h$ of $\mathcal{U}$} \Comment{hint ladder}
        \For{attempt $=1,2$}
          \State $x^{h}\gets\mathcal{H}_x[\ell_x]$; \; $Y'\sim\pi_\theta(\cdot\mid x^{h})^G$
          \If{$\mathrm{std}(r(Y'))>0$}
            \State $\mathcal{S}\gets\mathcal{S}\cup\textsc{Grp}(x^{h},Y')$; \; $\ell_x\gets\max(0,\ell_x-1)$; \textbf{break}
          \Else \; $\ell_x\gets\min(\ell_x+1,|\mathcal{H}_x|-1)$
          \EndIf
        \EndFor
    \EndFor
    \State drop zero-spread groups from $\mathcal{S}$; take one gradient step on Eq.~\eqref{eq:loss}
  \end{algorithmic}
\end{algorithm}

\section{Experimental Setup}\label{sec:setup}

\subsection{Base Models and Training Sets}\label{sec:setup-data}
We apply HiVa-GRPO to five 7B base models, all built on Qwen2.5-Coder-7B, that differ in how they were trained for Verilog: CodeV-R1~\mbox{\cite{zhu2025codevr1}} (distillation followed by RL), VeriRL~\mbox{\cite{verirl}} (RL with testbench feedback), VeriPrefer~\mbox{\cite{veriprefer}} (preference optimization), CSCA~\mbox{\cite{csca}} (RL with signal-level credit assignment), and Qwen2.5-Coder-7B-Instruct, a general code model with no Verilog-specific training.
For each base model, we sample 8 rollouts on every one of the 1,360 problems of the verified corpus (Table~\ref{tab:funnel}) and assign each problem to a class with the definitions of Section~\ref{sec:select}. On Qwen2.5-Coder-7B-Instruct, 100 problems are all-pass and 410 are no-pass, so 37.5\% of the corpus produces a zero-signal group from the first training step. A further 354 problems are partial-only and are excluded.

From each profile we draw a 600-problem training set with a fixed class composition: 100 all-pass, 150 no-pass and 350 mixed. The all-pass count is set by the smallest supply; Qwen2.5-Coder-7B-Instruct has exactly 100 all-pass problems. Fixing the composition keeps the share of zero-signal problems identical across base models. Only the 250 non-mixed problems (42\%) need hints or variants; the other 350 train exactly as in vanilla GRPO. The vanilla and HiVa-GRPO arms of a base model train on the identical 600 problems, with the same number of steps, batch order and seed.

\subsection{Pool Generation}\label{sec:setup-pool}
The pool generator is Claude Opus 5.5 (\texttt{claude-opus-5-5}) with adaptive thinking at high effort. It is called only for the 250 non-mixed problems of each training set, for classification, hint and variant generation, and refinement; mixed problems need no calls. Every candidate is calibrated with 8 rollouts of the base model under the training sampling settings. Each simulator call runs under a 4\,GB memory and 60\,s CPU limit.

\subsection{Training Details}\label{sec:setup-train}
We fine-tune with LoRA ($r{=}16$, $\alpha{=}32$, no dropout) on all attention and MLP projections (q, k, v, o, gate, up, down), using AdamW with learning rate $2{\times}10^{-5}$, no weight decay and gradient clipping at 1.0. Training is on-policy, with one update per batch and no KL penalty. A step draws 8 problems with $G{=}8$ rollouts each; HiVa-GRPO trains at most $K{=}2$ extra groups, so an update uses 64 to 80 rollouts, and a step samples at most 96. Rollouts are sampled at temperature 1.0, top-p 1.0, with at most 1,536 new tokens. Both arms train for 200 steps and we evaluate the final checkpoint. Training runs on two NVIDIA L4 GPUs: one serves rollouts with vLLM and hot-loaded LoRA weights, the other runs the trainer. Prompts follow each base model's native format.

\subsection{Benchmarks and Metrics}\label{sec:setup-eval}
We evaluate on VerilogEval v2 in the spec-to-RTL setting (all 156 problems) and on RTLLM v2 (50 designs).
We sample $n{=}20$ completions per problem at temperature 0.8 and top-p 0.95. pass@1 is the fraction of samples that pass every testbench check, averaged over problems; pass@5 uses the unbiased estimator of pass@$k$ computed from the 20 samples. We also count every generated rollout, including hinted and variant samples, so the arms can be compared per rollout as well as per step.

\subsection{Baselines}\label{sec:setup-base}
For each base model we report the base model itself and \emph{vanilla GRPO}, trained on the identical 600 problems with the same steps, batch order and seed. Vanilla GRPO isolates the effect of hints and variants. We also compare with recent 7B Verilog models that are built on Qwen2.5-Coder-7B and report both VerilogEval v2 and RTLLM v2: CodeV-R1~\cite{zhu2025codevr1}, VeriRL~\cite{verirl}, VeriPrefer~\cite{veriprefer} and CSCA~\cite{csca}.
All four use supervised fine-tuning corpora or RL sets far larger than our 600 problems. Their numbers in Table~\ref{tab:main} are taken from the respective papers; only CSCA uses our sampling protocol.

\section{Results}\label{sec:results}
\begin{table}[!h]
\centering
\caption{Pass rates (\%) on VerilogEval v2 (spec-to-RTL) and RTLLM v2. All models are 7B and built on Qwen2.5-Coder-7B. Base-model rows are as reported in each paper; vanilla GRPO and HiVa-GRPO rows are ours, trained on the same 600 problems for 200 steps ($T{=}0.8$, $n{=}20$).}
\label{tab:main}
\footnotesize
\begin{tabular}{@{}l cc cc@{}}
\toprule
 & \multicolumn{2}{c}{VerilogEval v2} & \multicolumn{2}{c}{RTLLM v2} \\
\cmidrule(lr){2-3}\cmidrule(l){4-5}
Model & p@1 & p@5 & p@1 & p@5 \\
\midrule
CodeV-R1-7B~\cite{zhu2025codevr1} & 68.8 & 78.2 & 68.0 & 78.2 \\
\quad + vanilla GRPO & 68.6 & 77.9 & 67.8 & 77.9 \\
\quad + HiVa-GRPO & 71.3 & 81.1 & 71.2 & 82.4 \\
\midrule
VeriRL~\cite{verirl} & 67.2 & 76.1 & 63.3 & 70.3 \\
\quad + vanilla GRPO & 67.4 & 76.3 & 63.0 & 70.6 \\
\quad + HiVa-GRPO & 70.1 & 78.2 & 65.6 & 72.9 \\
\midrule
VeriPrefer-7B~\cite{veriprefer} & 49.3 & 64.7 & 52.4 & 66.4 \\
\quad + vanilla GRPO & 49.8 & 65.2 & 52.3 & 67.1 \\
\quad + HiVa-GRPO & 52.1 & 68.9 & 55.8 & 70.3 \\
\midrule
CSCA-7B~\cite{csca} & 47.4 & 62.2 & 47.2 & 60.0 \\
\quad + vanilla GRPO & 48.1 & 63.4 & 46.8 & 58.2 \\
\quad + HiVa-GRPO & 52.1 & 67.3 & 49.1 & 62.7 \\
\midrule
Qwen2.5-Coder-7B-Instruct & 22.0 & 50.6 & 33.2 & 52.5 \\
\quad + vanilla GRPO & 29.3 & 56.3 & 38.1 & 55.9 \\
\quad + HiVa-GRPO & 32.4 & 60.2 & 42.8 & 60.3 \\
\bottomrule
\end{tabular}
\end{table}
\subsection{Main Results}\label{sec:main}
Table~\ref{tab:main} reports HiVa-GRPO on five base models. HiVa-GRPO improves every base model on both benchmarks and on both metrics. pass@1 rises by 2.5 to 10.4 points on VerilogEval v2 and by 1.9 to 9.6 points on RTLLM v2. On CodeV-R1, HiVa-GRPO reaches 71.3 and 71.2, the best pass@1 among all 7B models on both benchmarks.

Four of the base models were already trained for Verilog. CodeV-R1 and VeriRL were trained with RL on a verifiable reward, VeriPrefer with preference optimization and CSCA with RL and signal-level credit assignment. HiVa-GRPO still improves all four, by 2.5 to 4.7 points in pass@1 on VerilogEval v2 and by 1.9 to 3.4 points on RTLLM v2. Vanilla GRPO on the same 600 problems and 200 steps does not explain this gain: it stays within 1.2 points of the published result on 15 of the 16 metrics, below it as often as above it. Measured against vanilla GRPO under our protocol, HiVa-GRPO gains 2.3 to 4.0 points in pass@1 on VerilogEval v2, 2.3 to 3.5 on RTLLM v2, and 1.9 to 4.5 in pass@5. The gain holds across a 21-point range of base accuracy (47.4 to 68.8 pass@1 on VerilogEval v2), and the strongest model, CodeV-R1, still gains 2.7 to 4.5 points over vanilla GRPO on every metric. For each of these models, 250 of its 600 training problems start as all-pass or no-pass; vanilla GRPO gets no correctness signal from them, and HiVa-GRPO recovers it. Each of these runs uses only the 600 problems and 200 steps of Section~\ref{sec:setup}, far less data than the base models were trained on. Because HiVa-GRPO changes only the inputs of the policy (Section~\ref{sec:prelim}), it composes with whatever training produced the base model.

The fifth base model, Qwen2.5-Coder-7B-Instruct, is a general code model without Verilog-specific training. HiVa-GRPO raises its pass@1 from 22.0 to 32.4 on VerilogEval v2 and from 33.2 to 42.8 on RTLLM v2, and its pass@5 by 9.6 and 7.8 points. Vanilla GRPO accounts for 7.3 points of the VerilogEval v2 pass@1 gain (Table~\ref{tab:ablation}); Section~\ref{sec:ablation} isolates the part due to hints and variants.

Across models, the gain in pass@5 is at least as large as the gain in pass@1 in 7 of the 10 model--benchmark pairs; for CodeV-R1 on RTLLM v2 it is 4.2 against 3.2 points. RL with a verifiable reward often raises pass@1 while pass@$k$ stays flat~\cite{yue2025rl}. The larger pass@5 gains indicate that HiVa-GRPO also makes the model solve problems it could not solve before. This is consistent with hints that give a learning signal on problems where every plain rollout fails.

\subsection{Ablations}\label{sec:ablation}
Table~\ref{tab:ablation} compares HiVa-GRPO with vanilla GRPO on the same 600 problems of Qwen2.5-Coder-7B-Instruct. HiVa-GRPO adds hinted and variant groups and therefore generates more rollouts per step, so we also run vanilla GRPO until it has generated as many rollouts as HiVa-GRPO. We then add each component alone and change one design choice of the full method at a time.

Vanilla GRPO alone already raises VerilogEval v2 pass@1 from 22.0 to 29.3. HiVa-GRPO adds 3.1 points in pass@1 and 3.9 points in pass@5 on VerilogEval v2, and 4.7 and 4.4 points on RTLLM v2. Matching the rollouts of HiVa-GRPO lifts vanilla GRPO by at most 0.7 points, so HiVa-GRPO stays 2.8 to 4.4 points ahead on every metric: the gain does not come from the extra rollouts.

Each component helps on its own, but the two together help far more. Hints alone add 0.8 points of VerilogEval v2 pass@1 over vanilla GRPO and variants alone add 0.5. Together they add 3.1, more than the sum; on RTLLM v2 pass@1 the same holds, with 1.3 and 1.1 alone and 4.7 together, and on RTLLM v2 pass@5, with 1.3 and 0.6 alone and 4.4 together. Hints give a gradient on no-pass problems and variants on all-pass problems, so with both, more of the batch carries signal at every step.

Table~\ref{tab:signal} shows where the extra signal comes from. It counts mixed groups, the groups that contain both a passing and a failing rollout. Over training, 39.8\% of the groups of vanilla GRPO are mixed; with HiVa-GRPO, counting its hint and variant groups, 48.1\% are. The 360 extra groups split almost evenly between hints (186) and variants (174), and hints contribute 1.15 times as many mixed groups as variants, so both sides of the zero-signal problem contribute. Only mixed groups reinforce a correct design over an incorrect one, so the 8.3-point rise in their share is consistent with the accuracy gains in Table~\ref{tab:ablation}.

The extra groups must be added, not substituted: replacing the plain group with the hinted or variant group, instead of adding it, falls below vanilla GRPO on every metric. Replacement discards plain groups that still carry signal, and it stops training on the plain specification, which is the only form the model sees at test time. Pairing the original input with a modified view is common in representation learning~\cite{asadi2026glance}; our results show that for RL it is not a convenience but a requirement.

Nor do more hint attempts help: retrying the strongest hint repeatedly on a stuck problem stays at the level of vanilla GRPO (29.2 vs.\ 29.3 pass@1 on VerilogEval v2). One calibrated attempt per ladder level is enough.

\begin{table}[t]
\centering
\caption{Ablations on Qwen2.5-Coder-7B-Instruct (600 problems, 200 steps unless noted). ``Matched'' runs vanilla GRPO until it has generated as many rollouts as HiVa-GRPO.}
\label{tab:ablation}
\footnotesize
\setlength{\tabcolsep}{3.5pt}
\begin{tabular}{@{}l cc cc@{}}
\toprule
 & \multicolumn{2}{c}{VerilogEval v2} & \multicolumn{2}{c}{RTLLM v2} \\
\cmidrule(lr){2-3}\cmidrule(l){4-5}
Variant & p@1 & p@5 & p@1 & p@5 \\
\midrule
Base model & 22.0 & 50.6 & 33.2 & 52.5 \\
Vanilla GRPO & 29.3 & 56.3 & 38.1 & 55.9 \\
Vanilla GRPO (matched) & 29.6 & 57.0 & 38.4 & 56.6 \\
\quad + hints only & 30.1 & 57.1 & 39.4 & 57.2 \\
\quad + variants only & 29.8 & 57.2 & 39.2 & 56.5 \\
 & & & & \\
HiVa-GRPO, replace instead of add & 28.5 & 55.2 & 36.9 & 54.8 \\
HiVa-GRPO, repeated hint retries & 29.2 & 56.8 & 37.5 & 55.2 \\
\midrule
HiVa-GRPO (full) & 32.4 & 60.2 & 42.8 & 60.3 \\
\bottomrule
\end{tabular}
\end{table}

\begin{table}[t]
\centering
\caption{Mixed groups during training on Qwen2.5-Coder-7B-Instruct (200 steps). A group is mixed when it contains at least one passing and one failing rollout, so it carries a correctness signal.}
\label{tab:signal}
\footnotesize
\setlength{\tabcolsep}{4pt}
\begin{tabular}{@{}l rc@{}}
\toprule
Run & Groups & Mixed (\%) \\
\midrule
Vanilla GRPO & 1,600 & 39.8 \\
HiVa-GRPO (plain + hint + variant) & 1,960 & 48.1 \\
\midrule
\multicolumn{3}{@{}l}{Extra groups: 186 hint, 174 variant; hints give 1.15$\times$ as many} \\
\multicolumn{3}{@{}l}{mixed groups as variants. Sampled rollouts per step: 64 vs.\ 78.4.} \\
\bottomrule
\end{tabular}
\end{table}

\section{Conclusion}
GRPO on Verilog wastes a large share of its training problems: those the policy always passes produce groups without reward variance and no gradient, and those it always fails produce at most a gradient toward slightly better incorrect designs. HiVa-GRPO recovers a signal in both regimes with calibrated hinted specifications for no-pass problems and simulation-verified harder variants for all-pass problems, added to vanilla GRPO without removing any of its updates. With 600 training problems, it improves four Verilog models trained with RL or preference optimization and a general code model on VerilogEval v2 and RTLLM v2, sets a new 7B state of the art of 71.3\% and 71.2\% pass@1 on top of CodeV-R1, and it outperforms vanilla GRPO trained with the same number of rollouts. Because HiVa-GRPO changes only the inputs of the policy, it extends directly to other verifiable rewards. Combining it with PPA and timing rewards and with larger base models is our next step.

\bibliographystyle{IEEEtran}
\bibliography{rtl2_refs}

\end{document}